\documentclass[aps,prl,reprint,superscriptaddress,longbibliography,floatfix,amsmath,amssymb]{revtex4-2}

\usepackage[T1]{fontenc}
\usepackage[utf8]{inputenc}
\usepackage{mathtools}
\usepackage{newtxtext}          
\usepackage[scaled=0.9]{helvet} 
\usepackage{newtxmath}
\usepackage{bm}
\usepackage{microtype}
\usepackage{xcolor}
\usepackage{tikz}
\usepackage{pgfplots}
\pgfplotsset{compat=1.15}
\usetikzlibrary{arrows.meta,positioning,calc,decorations.pathreplacing}
\usepackage[colorlinks=true,linkcolor=refblue,citecolor=citered,urlcolor=refblue]{hyperref}
\usepackage[capitalise]{cleveref}

\definecolor{refblue}{RGB}{0,50,200}
\definecolor{citered}{RGB}{190,20,20}
\definecolor{appgreen}{RGB}{0,120,50}
\newcommand{\applink}[2]{\hyperref[app:#1]{\textcolor{appgreen}{#2}}}
\newcommand{\appref}[1]{\applink{#1}{\mbox{Appendix~#1}}}
\definecolor{hl}{RGB}{31,94,117}
\definecolor{hlsoft}{RGB}{222,236,242}
\definecolor{warm}{RGB}{172,81,37}
\definecolor{warmsoft}{RGB}{247,231,221}
\definecolor{revold}{RGB}{174,40,47}
\definecolor{revnew}{RGB}{15,79,174}
\definecolor{ffrevision}{RGB}{121,44,153}
\newif\ifcomparing
\newif\ifreadingold
\def\compareview{compare}\def\oldview{old}\def\purpleview{purple}
\ifx\revisionview\compareview\comparingtrue\fi
\ifx\revisionview\oldview\readingoldtrue\fi
\newcommand{\revink}[1]{\color{#1}%
  \hypersetup{linkcolor=#1,citecolor=#1,urlcolor=#1}}
\newcommand{\ffmark}{\ifcomparing\revink{revnew}\else
  \ifx\revisionview\purpleview\revink{ffrevision}\fi\fi}

\ifcomparing
  \hypersetup{linkcolor=black,citecolor=black,urlcolor=black}
  \colorlet{appgreen}{black}
  \newcommand{\reviewkey}{%
    \hbox to\hsize{\hfil\sffamily\footnotesize\bfseries
      \textcolor{revold}{\rule{1em}{.5ex}\enspace Old wording}\qquad
      \textcolor{revnew}{\rule{1em}{.5ex}\enspace New wording}\qquad
      \textcolor{black}{\rule{1em}{.5ex}\enspace Unchanged}\hfil}%
    \nobreak\smallskip\noindent}
  \newcommand{\revbibitem}[2][]{%
    \def\thisref{#2}\def\firstref{AtiaAharonov2017}\def\secondref{GuSommaSahinoglu2021}%
    \ifx\thisref\firstref\color{revnew}\else
      \ifx\thisref\secondref\color{revnew}\else\color{black}\fi\fi
    \originalbibitem[#1]{#2}}
\fi
\hypersetup{pdftitle={Decoded Quantum Interferometry Is the Dual of Encoded Hamiltonian Simulation}}

\newcommand{\FF}{\mathbb{F}_2}
\newcommand{\cA}{\mathcal{A}}
\newcommand{\cC}{\mathcal{C}}
\newcommand{\cH}{\mathcal{H}}
\DeclareMathOperator{\Tr}{Tr}

\DeclareMathOperator{\im}{im}
\newcommand{\drel}{d_{\mathrm{rel}}}
\newcommand{\ket}[1]{|#1\rangle}
\newcommand{\bra}[1]{\langle #1|}
\newcommand{\dket}[1]{|#1\rangle\!\rangle}
\newcommand{\dbra}[1]{\langle\!\langle #1|}
\newcommand{\T}{^{\mathsf{T}}}
\newcommand{\dg}{^{\dagger}}
\newcommand{\Had}{\mathsf{H}}

\newcommand{\rr}{\raggedright\let\\\tabularnewline}
\newcounter{defcount}
\newcounter{rescount}
\newcounter{corcount}
\newenvironment{definitionL}[1]{\par\addvspace{4pt plus 1pt}\refstepcounter{defcount}%
   \noindent\textbf{Definition~\thedefcount\ (#1).}\ \itshape\ignorespaces}{\par\addvspace{4pt plus 1pt}}
\newenvironment{resultL}[1]{\par\addvspace{4pt plus 1pt}\refstepcounter{rescount}%
   \noindent\textbf{Result~\therescount\ (#1).}\ \itshape\ignorespaces}{\par\addvspace{4pt plus 1pt}}
\newenvironment{corollaryL}[1]{\par\addvspace{4pt plus 1pt}\refstepcounter{corcount}%
   \noindent\textbf{Corollary~\thecorcount\ (#1).}\ \itshape\ignorespaces}{\par\addvspace{4pt plus 1pt}}
\newenvironment{remarkL}{\par\addvspace{4pt plus 1pt}%
   \noindent\textbf{Remark.}\ \ignorespaces}{\par\addvspace{4pt plus 1pt}}

\crefname{figure}{Fig.}{Figs.}\Crefname{figure}{Figure}{Figures}
\crefname{table}{Table}{Tables}\Crefname{table}{Table}{Tables}
\crefname{equation}{Eq.}{Eqs.}\Crefname{equation}{Equation}{Equations}

\renewcommand{\revink}[1]{\color{#1}}

\definecolor{refpurple}{RGB}{115,45,145}
\definecolor{refblue}{RGB}{0,50,200}
\definecolor{citered}{RGB}{190,20,20}
\definecolor{appgreen}{RGB}{0,120,50}

\hypersetup{
    linkcolor=refpurple,
    citecolor=citered,
    urlcolor=refblue
}

\crefformat{equation}{#2\textcolor{refblue}{Eq.~(#1)}#3}
\Crefformat{equation}{#2\textcolor{refblue}{Equation~(#1)}#3}
\begin{document}

\title{Decoded Quantum Interferometry Is the Dual of Encoded Hamiltonian Simulation}
\author{Zhong-Xia Shang}
\email{zhongxia.shang@math.ku.dk}
\affiliation{Department of Mathematical Sciences, University of Copenhagen, Universitetsparken 5, 2100 Copenhagen, Denmark}

\author{Daniel Stilck França}
\email{dsfranca@math.ku.dk}
\affiliation{Department of Mathematical Sciences, University of Copenhagen, Universitetsparken 5, 2100 Copenhagen, Denmark}

\begin{abstract}
Decoded quantum interferometry (DQI) is a recent breakthrough in quantum
algorithms for structured optimization problems with potential superpolynomial speedup
over known classical counterparts. Homomorphic
polynomial transduction (HPT) generalizes DQI and explains it as a
transduction from a source Hamiltonian $H_A$ to a target Hamiltonian $H_B$, related by a $*$-homomorphism: the Choi state of a polynomial $p(H_A)$ is
transformed into that of $p(H_B)$. We show that this static problem is the
dual of a dynamical one, in which the evolution $e^{-iH_Bt}$ is realized
from $e^{-iH_At}$ by 
encoded Hamiltonian simulation. The same pair of Hamiltonians has two readings.
For the dynamics, the source and the target space are read as the physical and the logical
space of a stabilizer code. An isometry $V$ encodes and acts
as a generator matrix, and since $V^\dagger V=I$, the simulation is exact
for all states and times, without any degree limitation.
For the statics, they are read as a space of errors and the space of their syndromes. The adjoint $V^\dagger$ acts as a parity-check
matrix, and since $VV^\dagger=\Pi$ is a projector, the polynomial degree is limited below half the relative distance of the quotient code between source and target, or the least number of terms in a stabilizer of $\Pi$ other than the
identity. The two problems are thus related like encoding and decoding, and for classical Hamiltonians the duality is exactly that between a classical code and its dual. As two additional results of independent
interest, we present fast-forwarding transduction as a systematic framework for extending known fast-forwarding algorithms to broader families of Hamiltonians, as exemplified by the Kitaev spin-orbital model, and we show that simulating the time evolution of relation-free (redundancy-free) Hamiltonians is BQP-complete.
\end{abstract}

\maketitle

\emph{Introduction.---}Decoded quantum interferometry
(DQI)~\cite{JordanDQI2025} is a promising new quantum algorithmic primitive for solving optimization problems. It prepares, for a classical cost function $f$, the
state $\sum_xp(f(x))\ket{x}$ with a polynomial $p$, and it reduces this task
to the decoding of a classical code. Homomorphic polynomial transduction
(HPT)~\cite{ShangFranca2026,ShangWangFranca2026} explains DQI as a transduction of static states
from one Hamiltonian to another. The cost function is a \emph{target} Hamiltonian
$H_B$, a sum of commuting Pauli terms, and the output state of DQI is, up to a copy
of its register, the Choi state of the operator $p(H_B)$: the state that
results when $p(H_B)$ acts on one half of a maximally entangled state of the
system and a reference. This Choi state is called the \emph{polynomial state} of
the target.
\begin{figure}[t]
\centering
\begin{tikzpicture}[x=1cm,y=1cm,>={Stealth[length=2.3mm]},font=\footnotesize]
\tikzset{tag/.style={font=\scriptsize,text=black!65},
         head/.style={font=\footnotesize\fontseries{b}\selectfont}}
\node[head,text=warm,anchor=base] at (-2.65,6.25) {Dynamical transduction};
\node[head,text=hl,anchor=base] at (2.65,6.25) {Static transduction};
\node[tag,anchor=base] at (2.65,5.97) {(DQI: relation-free case)};
\foreach \y/\name/\ham in {5.17/source space/$H_A$, 0/target space/$H_B$}{
  \draw[draw=black!55,line width=0.6pt,fill=black!5,rounded corners=2pt] (-1.3,\y) rectangle ++(2.6,0.6);
  \node at (0,\y+0.3) {\name\ \ \ham};}
\draw[->,black!45,line width=0.5pt] (0,5.17) -- (0,0.6);
\node[tag,fill=white,inner sep=2pt,align=center] at (0,4.57) {$\pi$\\ $*$-homomorphism};
\foreach \y/\name in {4.27/physical space, 0.7/logical space}{
  \draw[draw=warm!70,line width=0.5pt,fill=warmsoft,rounded corners=2pt] (-3.9,\y) rectangle ++(2.5,0.6);
  \node[text=warm!85!black] at (-2.65,\y+0.3) {\name};}
\foreach \y/\name in {4.27/error space, 0.7/syndrome space}{
  \draw[draw=hl!70,line width=0.5pt,fill=hlsoft,rounded corners=2pt] (1.4,\y) rectangle ++(2.5,0.6);
  \node[text=hl] at (2.65,\y+0.3) {\name};}
\foreach \s in {-1,1}{
  \draw[->,black!55,line width=0.5pt,densely dashed] (\s*1.3,5.47) -- (\s*2.65,5.47) -- (\s*2.65,4.87);
  \node[tag,anchor=south,inner sep=2pt] at (\s*1.95,5.47) {read as};
  \draw[->,black!55,line width=0.5pt,densely dashed] (\s*1.3,0.3) -- (\s*2.65,0.3) -- (\s*2.65,0.7);
  \node[tag,anchor=north,inner sep=2pt] at (\s*1.95,0.3) {read as};}
\node[inner sep=0pt] at (-3.65,3.88) {$e^{-iH_At}$};
\node[inner sep=0pt] at (-3.65,1.62) {$e^{-iH_Bt}$};
\node[tag,anchor=west,inner sep=0pt] at (-3.1,3.88) {given};
\node[tag,anchor=west,inner sep=0pt] at (-3.1,1.62) {wanted};
\draw[->,warm,line width=1.2pt] (-3.65,3.6) -- (-3.65,2.03);
\node[anchor=west,align=left,inner sep=0pt,font=\footnotesize\linespread{0.92}\selectfont] at (-3.4,2.81)
   {encoding\\ generator matrix $\Gamma$:\\ $V\,P(v)\,V\dg=\pm P(\Gamma v)\,\Pi$\\ $V\dg V=I$:\\ no condition};
\foreach \y/\lab/\tg in {3.88/$p(H_A)$/given, 1.62/$p(H_B)$/wanted}{
  \draw[line width=0.5pt] (4.25,\y+0.17) -- (3.22,\y+0.17)
     arc[start angle=90,end angle=270,radius=0.17] -- (4.25,\y-0.17);
  \node[draw,line width=0.4pt,fill=white,inner sep=1.3pt,rounded corners=0.8pt,font=\scriptsize]
     at (3.7,\y+0.17) {\lab};
  \node[tag,anchor=east,inner sep=0pt] at (2.95,\y) {\tg};}
\draw[->,hl,line width=1.2pt] (3.65,3.6) -- (3.65,2.03);
\node[anchor=east,align=right,inner sep=0pt,font=\footnotesize\linespread{0.92}\selectfont] at (3.4,2.81)
   {decoding\\ parity-check matrix $\Gamma^\star$:\\ $V\dg P(u)\,V=\pm P(\Gamma^\star u)$\\ $VV\dg=\Pi$:\\ only if $2D<\drel$};
\end{tikzpicture}
\caption{The duality. The source and the target space, related by the
$*$-homomorphism $\pi$ of HPT, are read in two ways. Left: as the physical
and the logical space of a stabilizer code; encoding by the isometry $V$,
with generator matrix $\Gamma$, turns the evolution under the source into
that under the target. Since $V\dg V=I$, there is no degree limitation. Right: as the spaces of errors and of their
syndromes; decoding by the adjoint $V\dg$, with parity-check matrix
$\Gamma^\star$, turns the polynomial state of the source into that of the
target, but only if $2D<\drel$, since $VV\dg=\Pi$. Syndromes determine errors only below
half the relative distance. DQI is the relation-free special case.}
\label{fig:duality}
\end{figure}
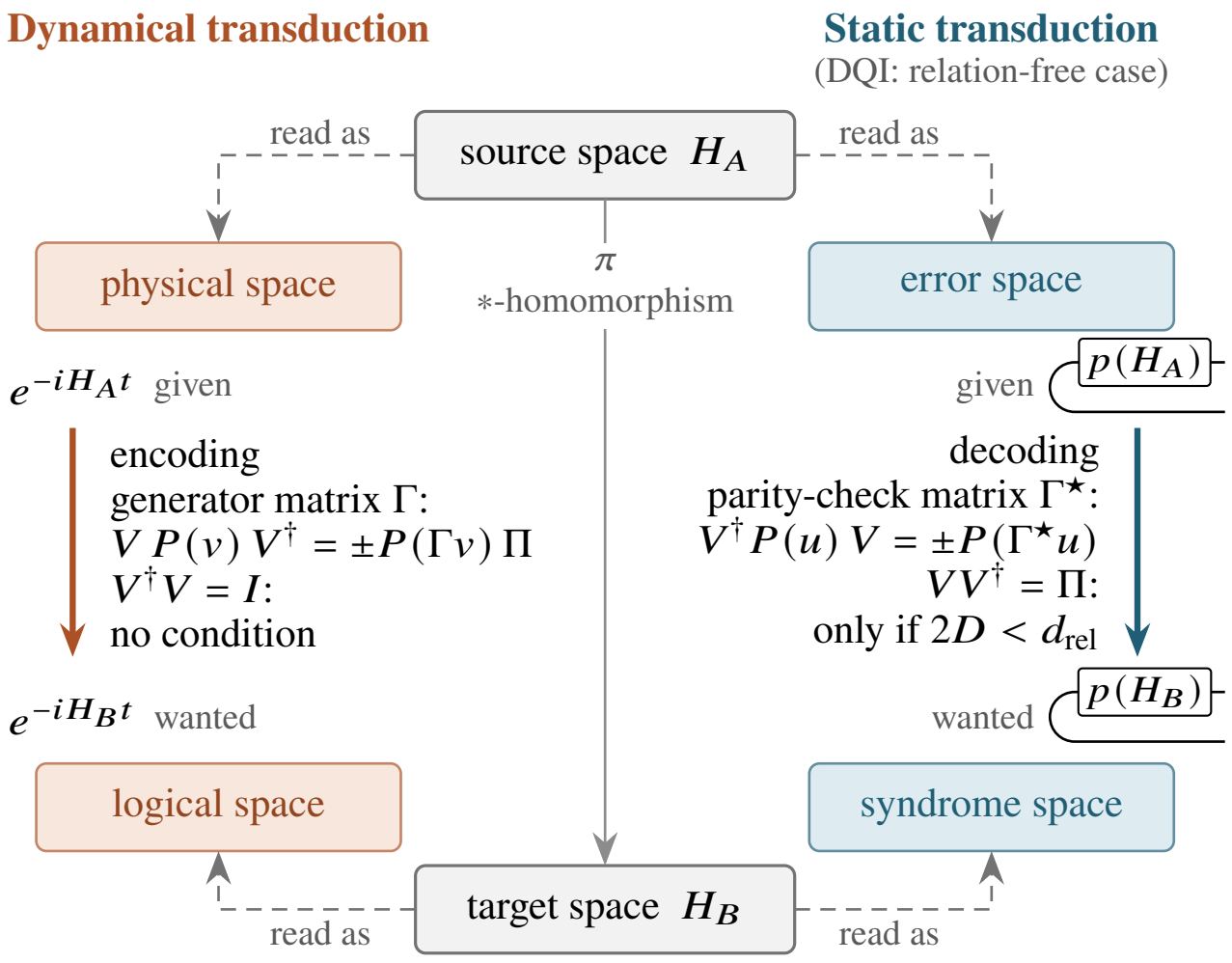
The \emph{source} $H_A$
has one free spin for each term. Its polynomial state, the Choi state of
$p(H_A)$, is easy to prepare, and DQI transduces it into that of the
target. The terms of the target satisfy
multiplicative relations that the free spins do not satisfy, and the
transduction has to tell apart products of terms that differ by a relation.
This is the decoding problem of the code that the relations form. Its
solution is unique if the degree $D$ of $p$ satisfies $2D<d$, where $d$ is
the distance of this code. This picture also applies to Hamiltonian DQI
(HDQI)~\cite{HDQI2025}, in which the terms need not commute, and it carries
over naturally to nonuniform couplings~\cite{ShangFranca2026,ShangWangFranca2026}. HPT finds
that the source and the target are connected by a $*$-homomorphism~\cite{Murphy1990}, which
maps the terms of the source to those of the target. This homomorphism
allows the source to have relations. The decoding then generalizes to a
relative decoding, that of the quotient code between source and target: only
the new relations of the target have to be decoded, and $d$ is replaced by
the
relative distance $\drel\ge d$, the least weight of a new relation, which
can be much larger than $d$~\cite{ShangFranca2026,ShangWangFranca2026}.\looseness=-1

DQI can thus be understood as the solution of a static problem: the
polynomial state of a source is transformed into that of a
target. In this Letter we consider a second, similar problem for the same
pair of Hamiltonians, a dynamical one: the time evolution of the target is
to be obtained from that of the source. We define the two
problems and show that they are dual to each other like encoding and
decoding (\cref{fig:duality}).

\emph{The two problems.---}Following Refs.~\cite{ShangFranca2026,ShangWangFranca2026}, we
consider a source and a target Hamiltonian with the same real couplings
$h_j$, whose terms $a_j=\pm P(u_j)$ and $b_j=\pm P(v_j)$ are signed Pauli
strings on $n_A$ and $n_B$ qubits:
\predisplaypenalty=0 
\begin{equation}\label{eq:H}
\begin{gathered}
   H_A(h)=\sum_{j=1}^{m}h_j\,a_j,\qquad H_B(h)=\sum_{j=1}^{m}h_j\,b_j ,\\
   P(x|z)=\bigotimes_{r=1}^{n}i^{\,x_rz_r}X^{x_r}Z^{z_r} ,\\
   \Lambda_A=\begin{pmatrix}u_1&\cdots&u_m\end{pmatrix},\qquad
   \Lambda_B=\begin{pmatrix}v_1&\cdots&v_m\end{pmatrix} .
\end{gathered}
\end{equation}
\predisplaypenalty=10000 
Here $P(x|z)$ is the Pauli string on $n$ qubits with the label
$(x|z)\in\FF^{2n}$. Labels of the source are written $u\in\FF^{2n_A}$ and
labels of the target $v\in\FF^{2n_B}$, and those of the terms are the
columns of the label matrices $\Lambda_A$ and $\Lambda_B$. The symplectic
product $\langle u,u'\rangle=x\cdot z'+z\cdot x'$ of two labels vanishes
exactly if their Pauli strings commute. A matrix
$\Gamma\in\FF^{2n_A\times2n_B}$ maps labels of the target to labels of the
source, and $\Gamma^\star$ denotes its transpose with respect to the
symplectic product,
$\langle u,\Gamma v\rangle=\langle\Gamma^\star u,v\rangle$. They define the code
$\mathcal{L}=\{\Gamma v\}$ and its dual $\mathcal{L}^\perp=\ker\Gamma^\star$.

A
\emph{guide} $q$ is a polynomial of degree $D$ in the terms, with
$q_A=q(a_1,\dots,a_m)$ and $q_B=q(b_1,\dots,b_m)$. Its \emph{polynomial
states} are~\cite{ShangFranca2026,ShangWangFranca2026}
\begin{equation}\label{eq:poly}
   \ket{\psi^q_A}=\frac{\dket{q_A}}{\sqrt{N_A}},\qquad
   N_A=\langle\!\langle q_A|q_A\rangle\!\rangle=\frac{\Tr(q_A\dg q_A)}{2^{n_A}} ,
\end{equation}
and likewise $\ket{\psi^q_B}$ with $q_B$, $N_B$, and $n_B$, where
$\dket{x}=(x\otimes I)\ket{\Phi}$ is the Choi state of an operator $x$: the
operator acts on one half of the maximally entangled state $\ket{\Phi}$ of
the system and a reference copy.

\begin{table}[t]
\caption{The two problems and the two readings of the source and the target
space.}
\label{tab:duality}
\begin{ruledtabular}
\begin{tabular}{@{}l@{\hspace{6pt}}p{2.6cm}@{\hspace{6pt}}p{3.0cm}@{}}
 & \rr Dynamics: encoding & \rr Statics: decoding\\
\hline
Task & \rr evolve a state of $B$ & \rr prepare a polynomial state of $B$\\
Source space & \rr physical space & \rr error space\\
Target space & \rr logical space & \rr syndrome space\\
Map & \rr encoder $V$ & \rr adjoint $V\dg$, or $\pi$\\
Pauli labels & \rr $v\mapsto\Gamma v$ & \rr $u\mapsto\Gamma^\star u$\\
Role of the matrix & \rr generator of $\mathcal{L}$ & \rr parity check of $\mathcal{L}^\perp$\\
New relations & \rr stabilizers & \rr undetected errors\\
Property & \rr injective, $V\dg V=I$ & \rr $2^k$-to-one, $VV\dg=\Pi$\\
Condition & \rr none & \rr $2D<\drel$\\
\end{tabular}
\end{ruledtabular}
\end{table}

\begin{definitionL}{static problem}\label{def:static}
Given the polynomial state $\ket{\psi^q_A}$ of the source for a guide $q$,
prepare the polynomial state $\ket{\psi^q_B}$ of the target for the same
guide.
\end{definitionL}

The reduced state of the system is
$\rho^q_A=q_Aq_A\dg/\Tr(q_Aq_A\dg)$, and likewise for $B$. For a guide
$q=p(H)$ the polynomial state purifies a Gibbs state if $p(E)$ approximates
$e^{-\beta E/2}$~\cite{ShangWangFranca2026} and a state of low energy if $p(E)=(\mu-E)^D$. For a
classical cost function $f$ it is proportional to
$\sum_xp(f(x))\ket{x}\ket{x}$, which becomes the state of DQI when the
second copy of $x$ is erased. A solution is called a static
transduction, the transduction of Ref.~\cite{ShangFranca2026}.

\begin{definitionL}{dynamical problem}\label{def:dynamical}
Given a state $\rho_B$ of the target and the ability to evolve states under
the source, by $U_A(t)=e^{-iH_At}$, prepare the evolved state
$U_B(t)\rho_BU_B(t)\dg$ of the target, where $U_B(t)=e^{-iH_Bt}$.
\end{definitionL}

Here we ask whether simulating the dynamics of one Hamiltonian also
enables that of another. A solution is called a dynamical transduction.

\emph{The duality.---}The homomorphism of HPT, $\pi(a_j)=b_j$, has two readings, one for each
problem. Assume that the terms of the target satisfy the relations of the
source and $k$ further ones (made precise below). Then
the new relations are the stabilizers of a code~\cite{Gottesman1997}, and an
isometry $V\colon\cH_B\to\cH_A$, the \emph{encoder}, satisfies
\begin{equation}\label{eq:encoder}
   a_j\,V=V\,b_j\qquad\text{for all } j .
\end{equation}

\begin{resultL}{dynamics is encoding}\label{res:dyn}
For the dynamics, the source space is read as the physical and the target
space as the logical space of the code: the target is the logical
Hamiltonian, and the source is its counterpart in the physical space,
\begin{equation}\label{eq:logical}
   H_B=V\dg H_A\,V .
\end{equation}
On the labels of Pauli strings, $V$ acts as a generator matrix $\Gamma$
(made precise below). The
dynamical problem is solved by encoded Hamiltonian simulation. The state,
which is given in the logical space, is encoded by $V$, evolved under the
source, and mapped back by $V\dg$; both maps are Clifford circuits. Since
$V\dg V=I$, this is exact for all states and all times, without any degree
condition.
\end{resultL}

\begin{resultL}{statics is decoding}\label{res:stat}
For the statics, the source space is read as a space of errors and the
target space as the space of their syndromes: a product of terms of the
source is an error, and the same product of terms of the target is its
syndrome. On their labels, the homomorphism $\pi(x)=V\dg xV$ acts as a
parity-check matrix $\Gamma^\star$, the transpose of $\Gamma$ with respect
to the symplectic product, and the new relations are the errors whose
syndrome vanishes. In the opposite direction a projector
appears,
\begin{equation}\label{eq:encoded}
   V H_B\,V\dg=H_A\,\Pi=\Pi\,H_A ,
\end{equation}
where $\Pi=VV\dg$ projects onto the code space: restricted to it, the
source is the target, written in the physical space. Since $\Pi$ is not the identity, different errors can have the same syndrome. The map from errors to syndromes preserves the inner products
of polynomial states of degree at most $D$ if and only if $2D<\drel$. It is
then an isometry, which a unitary circuit implements by decoding the errors
from their syndromes. This is the transduction of HPT, which contains DQI.
\end{resultL}

Physical versus logical space and error versus syndrome space are thus
related like a generator matrix and a parity-check matrix, and the two problems like encoding and decoding
(\cref{fig:duality,tab:duality}).
For classical Hamiltonians, $\Gamma$ and $\Gamma^\star$ reduce to the
generator matrix $G$ of a classical code and to its transpose, the
parity-check matrix of the dual code.

\emph{Homomorphism, encoder, and labels.---}Both results rest on three
maps, which are forms of one structure: the homomorphism $\pi$ on operators,
the encoder $V$ on states, and the matrices $\Gamma$ and $\Gamma^\star$ on
the labels of Pauli strings.

A vector $c\in\FF^m$ selects terms. Its weight $|c|$ is their
number, and its word $W_A(c)=a_1^{c_1}\cdots a_m^{c_m}$ is their product, a
multiple of $P(\Lambda_Ac)$. The words span the algebra $\cA_A$ generated by
the terms. The kernel $K_A=\ker\Lambda_A$ consists of
the \emph{relations} of $A$, the $c$ whose word is a multiple of the
identity, $W_A(c)=\zeta_A(c)\,I$, and likewise for $B$.

The precise requirement is that $a_i$ and $a_j$ commute
exactly if $b_i$ and $b_j$ do, and that every relation of the source is a
relation of the target with the same value: $K_A\subseteq K_B$ and $\zeta_A=\zeta_B$ on $K_A$. These
conditions hold if and only if there is a $*$-homomorphism
$\pi\colon\cA_A\to\cA_B$ with $\pi(a_j)=b_j$~\cite{ShangFranca2026,Murphy1990}. Then $\pi(H_A(h))=H_B(h)$ for all
couplings and $\pi(q_A)=q_B$ for all guides. The target thus has
$k=\dim K_B-\dim K_A$ independent \emph{new relations}.

The encoder is the adjoint of the homomorphism. We may assume $n_A=n_B+k$,
after adding idle qubits to one of the two systems (\appref{A}). For Pauli
terms an encoder always exists. It has the form
$V\ket{\psi}=C(\ket{\psi}\otimes\ket{0}^{\otimes k})$, where the Clifford
unitary $C$ with $C\dg a_jC=b_j\otimes Z^{f_j}$, $f_j\in\FF^k$, is found in
polynomial time (\appref{A}).
\cref{eq:encoder} implies $xV=V\pi(x)$ for all $x\in\cA_A$, and therefore
$\pi(x)=V\dg xV$, of which \cref{eq:logical} is the case $x=H_A$.
The encoder takes states of the target to states of the source. The
homomorphism takes operators, and with them their Choi states, from the
source to the target.

On the labels both maps are linear. Since $C$ is a Clifford
unitary~\cite{DehaeneDeMoor2003}, there is an injective matrix
$\Gamma$ such that
\begin{equation}\label{eq:labels}
   V\,P(v)=\pm P(\Gamma v)\,V,\qquad V\dg P(u)\,V=\pm P(\Gamma^\star u) .
\end{equation}
The second equation holds if $P(u)$ commutes with the stabilizers, the words
of the new relations, as all words $W_A(c)$ do; otherwise $V\dg P(u)V=0$ (\appref{B}). The encoder
thus acts as a generator matrix: $\Gamma$ maps the label of a logical
operator, the message, to the label of a physical operator, a codeword of
$\mathcal{L}$. The homomorphism acts as a
parity-check matrix: $\Gamma^\star$ maps the label of an error to its
syndrome, which vanishes on $\mathcal{L}^\perp$. As
symplectic transposes of each other, the two matrices are adjoint like $V$
and $V\dg$.

The parity-check matrix also relates the words of the source and of the
target. Since $\pi(W_A(c))=W_B(c)$, the second relation of \cref{eq:labels}
gives
\begin{equation}\label{eq:kernels}
\begin{gathered}
   \Lambda_B\,c=\Gamma^\star\Lambda_A\,c\qquad\text{for all } c\in\FF^m,\\
   K_A=\ker\Lambda_A\subseteq K_B=\ker\Gamma^\star\Lambda_A .
\end{gathered}
\end{equation}
The label of a word of the target is the syndrome of the same word of the
source. A relation of the target selects a source word whose label lies in
the kernel of the parity-check matrix. If this label does not vanish, the
word is an error without a syndrome, and the relation is new.

\emph{Dynamics: From the logical to the physical space.---}Result~\ref{res:dyn}
follows from \cref{eq:encoder}. The evolutions satisfy
\begin{equation}\label{eq:dyn}
   e^{-iH_At}\,V=V\,e^{-iH_Bt}\ \xrightarrow{\,V\dg V=I\,}\ e^{-iH_Bt}=V\dg\,e^{-iH_At}\,V .
\end{equation}
Indeed, $H_A^nV=VH_B^n$ for all $n$ by \cref{eq:encoder}. Encoding $\rho_B$, evolving under the source, and mapping back by $V\dg$
thus yields the wanted state $U_B(t)\rho_BU_B(t)\dg$. Besides the
evolution this requires only the Clifford circuit of the encoder,
$V\ket{\psi}=C(\ket{\psi}\otimes\ket{0}^{\otimes k})$: by the first
equation,
$C\dg U_A(t)\,C\,(\ket{\psi}\otimes\ket{0}^{\otimes k})=(U_B(t)\ket{\psi})\otimes\ket{0}^{\otimes k}$.
One adds $k$ qubits in the state $\ket{0}$, applies $C$, evolves under the
source, and applies $C\dg$, which returns the added qubits to $\ket{0}$ with
certainty. Every term commutes with the stabilizers,
the evolution therefore never leaves the code space, and the two maps
combine to $V\dg V=I$. Hence no
measurement and no condition are required. On the labels, a generator matrix is injective,
$\Gamma^\star\Gamma=I$: every message is recovered from its codeword,
whatever its weight.

As a natural corollary, we have the transduction of the fast-forwarding~\cite{AtiaAharonov2017,GuSommaSahinoglu2021} property from the source to the target.
\begin{corollaryL}{fast-forwarding transduction}\label{cor:ff}
If $H_A$ can be fast-forwarded, so can
$H_B$, with the same error bound over the same time interval.
\end{corollaryL}
\noindent Corollary~\ref{cor:ff} provides a systematic framework for
extending fast-forwarding from a known source $H_A$ to its
homomorphic images $H_B=\pi(H_A)$.

As an example of new fast-forwardable Hamiltonians out of this corollary, we consider the Kitaev spin--orbital model~\cite{SeifertSpinOrbital2020,ChulliparambilSixteen2020}. On an even-by-even square torus of $N$ sites, let $E$ be the
nearest-neighbor bonds $e=(i,j)$ oriented from even to odd.
Each site meets one bond of each type $\gamma(e)\in\{1,2,3,4\}$.
For spins $\sigma$ and orbitals $(\tau^1,\tau^2,\tau^3,\tau^4)=(X,Y,Z,I)$,
the model~\cite{SeifertSpinOrbital2020,ChulliparambilSixteen2020} reads
\begin{equation}
 \textstyle H_B=-K\sum_{e=(i,j)\in E}
 (\sigma_i^x\sigma_j^x+\sigma_i^y\sigma_j^y)
 \tau_i^{\gamma(e)}\tau_j^{\gamma(e)} .
\end{equation}
How can we fast-forward this 2$D$, non-commuting, 4-body interacting $H_B$? Our source is the hopping Hamiltonian
\begin{equation}
 \textstyle H_A=2iK\sum_{e=(i,j)\in E}u_e
 (f_i\dg f_j-f_j\dg f_i),
\end{equation}
where $f_i$ annihilates a fermion at site $i$. Set $u_e=I$
on a spanning tree and $u_e=Z_e$ on a separate link qubit
for each remaining bond (\cref{fig:kitaev-layout} in \appref{C}). $H_A$ and $H_B$ satisfy the required $*$-homomorphism. Result~\ref{res:dyn} then gives an
encoder $V$ with \mbox{$H_AV=VH_B$}. For fixed link bits,
$H_A$ describes exponentially fast-forwardable free fermions~\cite{AtiaAharonov2017,GuSommaSahinoglu2021}.
The link bits are conserved under the source dynamics, so we can use them to control
the fermionic rotations coherently. This gives exponential
fast-forwarding of $H_B$ (\appref{C}). In \appref{C}, we also give a second example where $H_B$ is an Ising chain which can be exponentially fast-forwarded from a permutation-invariant source $H_A$ via Ref.~\cite{GuSommaSahinoglu2021}. Although fast-forwarding may be achieved by other means in these examples, our framework makes the underlying principle explicit and provides a unified construction for both.

If the source has no relations, our
assumption concerns only the commutation pattern: such a Hamiltonian is a
source for every Hamiltonian whose terms commute and anticommute in the
same way. Every Hamiltonian has such a source construction: $a_j=X_j\prod_{i<j}Z_i^{\Sigma_{ij}}$ on $m$
qubits with $\Sigma_{ij}=\langle v_i,v_j\rangle$~\cite{ShangFranca2026,ShangWangFranca2026,HastingsSchmidhuber2026}. Result~\ref{res:dyn} therefore has the following
consequence.

\begin{resultL}{relation-free (redundancy-free) dynamics is BQP-complete}\label{res:bqp}
Whoever can evolve states under relation-free Hamiltonians can evolve them
under every Hamiltonian of Pauli terms. The simulation of relation-free
Hamiltonians is therefore BQP-complete.
\end{resultL}

It is BQP-hard because every Hamiltonian of Pauli terms has a relation-free
source: simulating it, together with a Clifford circuit, simulates the
Hamiltonian itself, a BQP-hard task. It is in BQP because quantum computers
simulate such Hamiltonians efficiently~\cite{NielsenChuang}.

\emph{Statics: From the error to the syndrome space.---}For
Result~\ref{res:stat}, expand the guide in words, $q_A=\sum_cx_cW_A(c)$ with
$|c|\le D$. Since $\pi$ is linear, $q_B=\sum_cx_cW_B(c)$ with the same
coefficients. The polynomial state of the source is thus a superposition of
the Choi states of the errors $W_A(c)$, and that of the target is
the same superposition for their syndromes $W_B(c)$. The Choi states of the two systems are related by
\begin{equation}\label{eq:vec}
   \dket{\pi(x)}=T\dket{x},\qquad T=2^{k/2}\,\bigl(V\dg\otimes V\T\bigr),
\end{equation}
for all $x\in\cA_A$. Up to normalization, the transduction map of HPT is
thus the adjoint of the encoder, applied to system and reference. On the
Choi states of Pauli strings it acts as the parity-check matrix,
$T\dket{P(u)}=\pm\dket{P(\Gamma^\star u)}$, which for the words of the
source is the label map of HPT~\cite{ShangFranca2026}. Here the two maps
combine in the other order, to $VV\dg=\Pi$: the map $T$ contains a
projection, and it is not an isometry,
$T\dg T=2^{k}\,\Pi\otimes\overline{\Pi}$.

One way to apply it is therefore to project. Applied to the maximally
entangled state, \cref{eq:encoded} reads for a polynomial
\begin{equation}\label{eq:proj}
\begin{aligned}
   &(\Pi\otimes I)\,\dket{p(H_A)}=\dket{V\,p(H_B)\,V\dg}\\
   &\quad=2^{-k/2}\,(C\otimes\overline{C})\bigl(\dket{p(H_B)}\otimes\ket{0}^{\otimes2k}\bigr) ,
\end{aligned}
\end{equation}
and likewise for every guide. The first equality is the projection onto the
code space, which yields the encoded polynomial state of the target. The
second shows that only a Clifford transformation remains: $C$
on the system and $\overline{C}$ on the reference, each with $k$ added
qubits in the state $\ket{0}$ (\appref{D}).
Measuring the $k$ stabilizers on the
system of $\ket{\psi^q_A}$ and inverting $C$ and $\overline{C}$ therefore prepares
$\ket{\psi^q_B}$ at every degree, but only if all outcomes are $+1$, which
has the probability $P_0=N_B/(2^kN_A)$. Any other outcome prepares the polynomial state
of one of the $2^k-1$ siblings (\appref{A}, \appref{D}). This probability is small: by
Result~\ref{res:stat}, $N_B=N_A$ and thus $P_0=2^{-k}$ for every guide
with $2D<\drel$, which is exponentially small in the number of new
relations.

DQI and HPT avoid the projection, the only step that can fail: a unitary
circuit takes its place.

\begin{resultL}{the projector defines the relative distance}\label{res:drel}
As a unitary, the static transduction has to preserve the inner products of
Choi states,
$\langle\!\langle\pi(x)|\pi(y)\rangle\!\rangle=\langle\!\langle x|y\rangle\!\rangle$.
Since $\pi(x)=V\dg xV$, they contain the projector $\Pi=VV\dg$, which is the
average of the stabilizers $S_c=\overline{\zeta_B(c)}\,W_A(c)$ of the code:
\begin{equation}\label{eq:projector}
\begin{gathered}
   \langle\!\langle\pi(x)|\pi(y)\rangle\!\rangle=2^{k}\,\langle\!\langle x|\Pi\,y\rangle\!\rangle ,\\
   \Pi=VV\dg=\frac{1}{2^{k}}\sum_{[c]\in K_B/K_A}S_c .
\end{gathered}
\end{equation}
The class $[c]=0$ gives $\langle\!\langle x|y\rangle\!\rangle$. A stabilizer
with $[c]\neq0$ contributes only if its weight, counted in terms, is at most
$D_x+D_y$, where $x,y$ in the algebra $\cA_A$ are combinations of words of
weight at most
$D_x$ and $D_y$, their degrees. The projector thus acts as $2^{-k}I$ below
the \emph{relative distance} $\drel$, the least weight of these stabilizers:
\begin{equation}\label{eq:gram}
\begin{aligned}
   \drel&=\min\bigl\{\deg z:\ z\in\cA_A,\ \Tr(\Pi z)\neq2^{-k}\,\Tr z\bigr\}\\
   &=\min_{0\neq[c]\in K_B/K_A}\ \min_{c'\in[c]}|c'|=\min_{c\in K_B\setminus K_A}|c| .
\end{aligned}
\end{equation}
\end{resultL}

\begin{remarkL}
The relative distance is not the distance $d$ of the code $K_B$ of the
parity-check matrix $\Gamma^\star$, which acts on the terms as
$\Gamma^\star\Lambda_A=\Lambda_B$ [\cref{eq:kernels}]. It is the least number
of terms whose product is an error without a syndrome:
\begin{equation}\label{eq:drelgamma}
\begin{aligned}
   \drel&=\min\{\,|c|:\ \Lambda_Ac\neq0,\ \Gamma^\star\Lambda_Ac=0\,\},\\
   d&=\min\{\,|c|:\ c\neq0,\ \Gamma^\star\Lambda_Ac=0\,\} .
\end{aligned}
\end{equation}
A relation of the source lies in the kernel of $\Gamma^\star\Lambda_A$, but
its word is proportional to the identity and not an error. Hence $\drel\ge d$, with equality
if the source has no relations, $\ker\Lambda_A=0$, as in DQI and HDQI~\cite{ShangFranca2026}.
\end{remarkL}

In Result~\ref{res:drel}, $S_c$ depends only on the class of $c$
modulo $K_A$. The $S_c$ are Pauli strings that commute with all terms $a_j$
and satisfy $S_cV=V$. They are the stabilizers of the
code, and $\Pi$ projects onto its code space.
The condition on the weight of a
stabilizer holds because words that are not
proportional are trace orthogonal, and $z=yx\dg$ contains words of weight at
most $D_x+D_y$ (\appref{E}).

By Result~\ref{res:drel}, the map $T$
preserves the inner products of all $\dket{x}$ and $\dket{y}$ of degree at
most $D$ if and only if
$2D<\drel$~\cite{ShangFranca2026}. Below this threshold, $T$ is thus an isometry on the polynomial
states of degree at most $D$, and a unitary circuit implements it with
certainty. This is the circuit of HPT generalizing DQI, which requires
an efficient relative decoder of the quotient code $K_B/K_A$ and operator Fourier transforms on the source and the target space. 

DQI is the classical case~\cite{JordanDQI2025}:
the terms of the target are $b_j=Z^{g_j}$ with the rows $g_j$ of a matrix
$G$, the source consists of free spins, $a_j=Z_j$, and the encoder is
$V\ket{x}=\ket{Gx}$ (\appref{F}). The dynamics uses $G$ as a generator matrix, encoding $x$ into the codeword $Gx$ whereas DQI uses $G\T$ as a parity-check matrix, recovering an error from its syndrome, and $\drel$ is the dual distance of the code of $G$. One matrix encodes in the dynamics and checks in the statics: in this sense DQI is exactly the dual of encoded classical Hamiltonian simulation.

\emph{Summary.---}In this work we showed that decoded quantum
interferometry is the dual of encoded Hamiltonian simulation; both are defined from the source-target pair. We have seen that the connections between $H_A$ and $H_B$ can be read in
two ways. As a quantum code it makes the source the physical and the
target the logical space. A dynamical simulation encodes into it, never
leaves it, and is exact at every degree. As a classical code it makes the
source a space of errors and the target that of their syndromes. HPT,
which generalizes DQI, decodes it, and we show that the distance is an
intrinsic property of the code projector $\Pi$. Our results bridge
Hamiltonian simulation, quantum error correction, and DQI from an
algebraic point of view, and we expect them to deepen our understanding of
quantum algorithms.

\emph{Acknowledgments.---}The authors would like to thank Stephen Jordan and Yufei Wang for valuable discussions and suggestions. Z.S. and D.S.F. acknowledge support by the ERC grant GIFNEQ 101163938. D.S.F. acknowledges financial support from the Novo Nordisk Foundation (Grant No. NNF20OC0059939 Quantum for Life).

\emph{Use of AI.---}The duality between the static and the dynamical problem
was observed and conjectured by the authors. Claude Fable and ChatGPT Astra helped to
formalize the results and helped with the writing. The authors take full responsibility for this paper.


\bibliography{Duality_Letter_PRL}

\onecolumngrid
\vspace{6pt}
\begin{center}\textbf{End Matter}\end{center}
\vspace{2pt}
\twocolumngrid
\setcounter{equation}{0}\renewcommand{\theequation}{A\arabic{equation}}\renewcommand{\theHequation}{appA.\arabic{equation}}
\phantomsection\label{app:A}\emph{Appendix A: Encoder and siblings.---}Recall that
$u_j$ and $v_j$ are the labels of $a_j$ and $b_j$, the columns of
$\Lambda_A$ and $\Lambda_B$ [\cref{eq:H}], and that $K_A=\ker\Lambda_A$ and
$K_B=\ker\Lambda_B$. Because $K_A\subseteq K_B$, the map
$\varphi\colon\Lambda_Ac\mapsto\Lambda_Bc$ is well defined on
$\im\Lambda_A$. It is surjective onto $\im\Lambda_B$, and its kernel has the
dimension $k$. Choose a linear map $f\colon\im\Lambda_A\to\FF^k$ that is
injective on $\ker\varphi$, put $f_j=f(u_j)$, and attach $k$ \emph{flag}
qubits to the target,
\begin{equation}\label{eq:flags}
   \tilde b_j=b_j\otimes Z^{f_j},\qquad
   Z^{f}=Z^{f_1}\otimes\cdots\otimes Z^{f_k} .
\end{equation}
The flags commute, so the
$\tilde b_j$ commute and anticommute like the $b_j$, and hence like the
$a_j$. The word of $c$ in the list $(\tilde b_j)$ has the label
$(\varphi(\Lambda_Ac),f(\Lambda_Ac))$, which vanishes only if
$\Lambda_Ac=0$. This list therefore has exactly the relations $K_A$, and
their values are $\zeta_B=\zeta_A$. If the two lists $(a_j)$ and
$(\tilde b_j)$ live on different numbers of qubits, we add idle qubits, on
which all terms act as the identity, to the smaller system. This changes
neither the commutation pattern nor the relations, and it is the reason for
the convention $n_A=n_B+k$. 

Two lists of signed Pauli strings on the same
number of qubits that agree in their commutation pattern, their relations,
and the values of the relations are related by a Clifford unitary,
$C\tilde b_jC\dg=a_j$, which is found in polynomial
time~\cite{DehaeneDeMoor2003,Rengaswamy2020}. One way is to map the
labels of an independent subset of the $\tilde b_j$ to those of the $a_j$ one
after the other, each by at most two gates $e^{-i\pi P(h)/4}$, which act on
labels as $u\mapsto u+\langle u,h\rangle h$, and to adjust the signs by a
Pauli string; the other terms follow, because the relations and their values
agree. Since $Z^{f_j}$ acts
trivially on $\ket{0}^{\otimes k}$, the isometry
$V=C(\,\cdot\,\otimes\ket{0}^{\otimes k})$ satisfies \cref{eq:encoder}. With
$\ket{s}$ in the place of $\ket{0}^{\otimes k}$ one obtains isometries $V_s$
with $a_jV_s=(-1)^{s\cdot f_j}V_sb_j$. Their ranges are orthogonal and span
$\cH_A$. Equivalently, $C\dg a_jC=b_j\otimes Z^{f_j}$, and
\begin{equation}\label{eq:sum}
   C\dg\,H_A(h)\,C=\sum_{s\in\FF^k}H_B(\sigma_sh)\otimes\ket{s}\bra{s}
\end{equation}
with $(\sigma_sh)_j=(-1)^{s\cdot f_j}h_j$. The source is the direct sum of
the target and of its $2^k-1$ \emph{siblings} $H_B(\sigma_sh)$, in which
some couplings have changed their sign. The projector
$\Pi_s=V_sV_s\dg$ selects the sector in which the stabilizer $S_c$ has the
eigenvalue $(-1)^{s\cdot f(\Lambda_Ac)}$, and $\Pi=\Pi_0$.

\setcounter{equation}{0}\renewcommand{\theequation}{B\arabic{equation}}\renewcommand{\theHequation}{appB.\arabic{equation}}
\phantomsection\label{app:B}\emph{Appendix B: Pauli labels.---}Let $J$ be the matrix of the symplectic
product, $\langle u,u'\rangle=u\T Ju'$, which exchanges the $x$ and the $z$
part of a label, let $M$ be the symplectic matrix of $C$, so that
$CP(u)C\dg=\pm P(Mu)$~\cite{DehaeneDeMoor2003}, and let $\iota$ embed the
labels of the target into those of the source by setting the $k$ flag
coordinates to zero, so that $P(v)\otimes I=P(\iota v)$. By \appref{A},
$C\dg W_A(c)C=W_B(c)\otimes Z^{t}$ with $t=\sum_jc_jf_j$, and therefore
$C\dg S_cC=I\otimes Z^{t}$ for $c\in K_B$: in the frame of $C$ the
stabilizers are the flag operators.

The first equation of \cref{eq:labels} follows by moving $P(v)$ through the
encoder,
\begin{equation}\label{eq:moveP}
   VP(v)=C\bigl(P(v)\otimes I\bigr)C\dg\,V=\pm P(\Gamma v)\,V ,\qquad
   \Gamma=M\iota .
\end{equation}
Both factors of $\Gamma$ preserve the symplectic product,
so $\Gamma\T J\,\Gamma=J$: the encoder preserves commutation.

For the second equation, conjugate first,
\begin{equation}\label{eq:sandwich}
   V\dg P(u)V=(\,\cdot\otimes\bra{0}^{\otimes k})\,
   C\dg P(u)C\,(\,\cdot\otimes\ket{0}^{\otimes k}) .
\end{equation}
The Pauli string $C\dg P(u)C$ acts on each flag as $I$, $Z$, $X$ or $Y$, and
commutes with the flag operator there exactly in the first two cases. A
$P(u)$ that commutes with all stabilizers therefore satisfies
$C\dg P(u)C=\pm P(v')\otimes Z^{t}$, and since
$\bra{0}^{\otimes k}Z^{t}\ket{0}^{\otimes k}=1$, $V\dg P(u)V=\pm P(v')$ is
again a Pauli string; otherwise a flag is flipped and $V\dg P(u)V=0$. In the
first case $P(v')$ commutes with $P(v)$ exactly if $P(u)$ commutes with
$P(\Gamma v)$, that is, $\langle v',v\rangle=\langle u,\Gamma v\rangle$ for
all $v$. The product is nondegenerate, so this determines
$v'=\Gamma^\star u$ with
\begin{equation}\label{eq:gstar}
   \Gamma^\star=J\,\Gamma\T J ,\qquad \Gamma^\star\Gamma=I ,
\end{equation}
where the second identity follows from $\Gamma\T J\,\Gamma=J$.

Every term commutes with the stabilizers, so the first case applies to the
terms and gives $\Lambda_B=\Gamma^\star\Lambda_A$ and hence
\cref{eq:kernels}. The code $\mathcal{L}=\{\Gamma v\}$ has the dimension
$2n_B$, because $\Gamma$ is injective, and its dual
$\mathcal{L}^\perp=\ker\Gamma^\star$ has the dimension $2k$. The dual contains the labels of the
stabilizers, which form the space $\Lambda_A(K_B)$ of dimension $k$, and a
label that commutes with all stabilizers lies in $\mathcal{L}^\perp$ only if
it is the label of a stabilizer. The two spaces meet only in zero, since
$\Gamma v\in\ker\Gamma^\star$ forces $v=\Gamma^\star\Gamma v=0$, and they
therefore span all labels of the source. Like $VV\dg=\Pi$, the product
$\Gamma\Gamma^\star$ is accordingly not the identity but the projection onto
$\mathcal{L}$ with the kernel $\mathcal{L}^\perp$. Hence
\begin{equation}\label{eq:shift}
   \Gamma\Lambda_Bc=\Gamma\Gamma^\star\Lambda_Ac=\Lambda_Ac+s_c
\end{equation}
with the label $s_c$ of a stabilizer.

\setcounter{equation}{0}\renewcommand{\theequation}{C\arabic{equation}}\renewcommand{\theHequation}{appC.\arabic{equation}}
\phantomsection\label{app:C}\emph{Appendix C: Fast-forwarding.---}Suppose
$C$ has $s$ gates and $G_A(t,\epsilon)$ gates suffice to simulate
$H_A$ for time $t$ with diamond-norm error at most $\epsilon$.
By \cref{eq:dyn}, we can simulate $H_B$ by applying $C$, running the
source simulator once, applying $C\dg$, and discarding the ancillas.
The channels before and after the simulation cannot increase the
error. Thus
\begin{equation}\label{eq:ffcost}
   G_B(t,\epsilon)\le G_A(t,\epsilon)+2s .
\end{equation}
Since $n_B\le n_A$ and both $n_A$ and $s$ are polynomial in $n_B$,
this proves Corollary~\ref{cor:ff}. 

\emph{The Kitaev model.---}Take Eq.~(1) of Ref.~\cite{SeifertSpinOrbital2020} on a torus
with even side lengths at least four and real couplings $K_e$.
In $H_B$ each site carries a spin and an orbital. For $H_A$,
put one qubit at each site and choose a spanning tree $T$
(\cref{fig:kitaev-layout}). Set $u_e=I$ on the $N-1$ tree bonds.
Each of the remaining $2N-(N-1)=N+1$ bonds carries a link
qubit on which $u_e=Z_e$ acts.
\begin{figure}[t]
\setcounter{figure}{0}
\renewcommand{\thefigure}{C\arabic{figure}}
\renewcommand{\theHfigure}{appC.\arabic{figure}}
\centering
\begingroup
\color{black}
\definecolor{ktSpin}{RGB}{34,101,158}
\definecolor{ktOrb}{RGB}{15,116,88}
\definecolor{ktSite}{RGB}{91,67,144}
\definecolor{ktLink}{RGB}{191,83,17}
\definecolor{ktTree}{RGB}{53,117,166}
\begin{tikzpicture}[x=7mm,y=7mm,font=\footnotesize,inner sep=0pt,
    line cap=round,line join=round,
    wire/.style={draw=black!45,line width=.45pt},
    branch/.style={draw=ktTree,line width=1.25pt},
    pics/spin/.style={code={
      \fill[ktSpin] (0,0) circle[radius=2.12pt];}},
    pics/orbital/.style={code={
      \draw[ktOrb,fill=ktOrb!20,line width=.65pt]
        (-1.88pt,-1.88pt) rectangle (1.88pt,1.88pt);}},
    pics/site/.style={code={
      \fill[ktSite] (0,0) circle[radius=2.68pt];}},
    pics/link/.style={code={
      \filldraw[fill=ktLink,draw=ktLink!80!black,line width=.3pt]
        (0,3.08pt)--(3.08pt,0)--(0,-3.08pt)--(-3.08pt,0)--cycle;}},
    pics/torus/.style={code={
      \fill[ktTree!12] (0,0) rectangle (1,-1);
      \foreach \n in {0,...,3}{
        \draw[wire] (0,-\n)--(4,-\n) (\n,0)--(\n,-4);
        \draw[draw=black!60,fill=white,line width=.48pt]
          (4,-\n) circle[radius=2.12pt] (\n,-4) circle[radius=2.12pt];
      }}}]
\node at (1.93,.69) {Target $H_B$ (32 qubits)};
\pic at (0,0) {torus};
\node at (.5,-.5) {$p$};
\foreach \x in {0,...,3} \foreach \y in {0,...,3}{
  \begin{scope}[shift={(\x,-\y)}]
    \draw[wire,fill=white,rounded corners=3.3pt]
      (-6.45pt,-3.53pt) rectangle (6.45pt,3.53pt);
    \pic at (-2.83pt,0) {spin};
    \pic at ( 2.83pt,0) {orbital};
  \end{scope}}
\pic at (.04,-4.57) {spin};
\node[anchor=west] at (.29,-4.57) {spin $\sigma$};
\pic at (2.12,-4.57) {orbital};
\node[anchor=west] at (2.37,-4.57) {orbital $\tau$};
\draw[-{Stealth[length=2.1mm]},line width=.72pt]
  (4.32,-1.55)--node[above=3pt,font=\small] {$V$} (5.49,-1.55);
\begin{scope}[shift={(5.86,0)}]
  \node at (1.99,.69) {Source $H_A$ (33 qubits)};
  \pic at (0,0) {torus};
  \draw[branch] (0,0)--(0,-3);
  \foreach \n in {0,...,3}{
    \draw[branch] (0,-\n)--(3,-\n);
    \foreach \x in {0,...,3} \pic at (\x,-\n) {site};
    \pic at (3.5,-\n) {link};
    \pic at (\n,-3.5) {link};}
  \foreach \x in {1,...,3} \foreach \y in {-.5,-1.5,-2.5}
    \pic at (\x,\y) {link};
  \foreach \x/\y in {.5/.23,-.24/-.5,.5/-1.23}
    \node[text=ktTree!75!black] at (\x,\y) {$I$};
  \node at (.5,-.5) {$p$};
  \node[anchor=west,text=ktLink!78!black] at (1.22,-.5) {$Z_e$};
  \pic at (.04,-4.57) {site};
  \node[anchor=west] at (.31,-4.57) {site qubit};
  \pic at (2.25,-4.57) {link};
  \node[anchor=west] at (2.52,-4.57) {link qubit};
\end{scope}
\end{tikzpicture}
\endgroup
\caption[Qubit placement on a square torus]{
Left: Qubit placement for the Kitaev model on a $4\times4$ torus. Right: Qubit placement for the source. The thick blue bonds form $T$. Only the right
edge $e$ of the shaded square $p$ carries a link qubit. \label{fig:kitaev-layout}}
\end{figure}
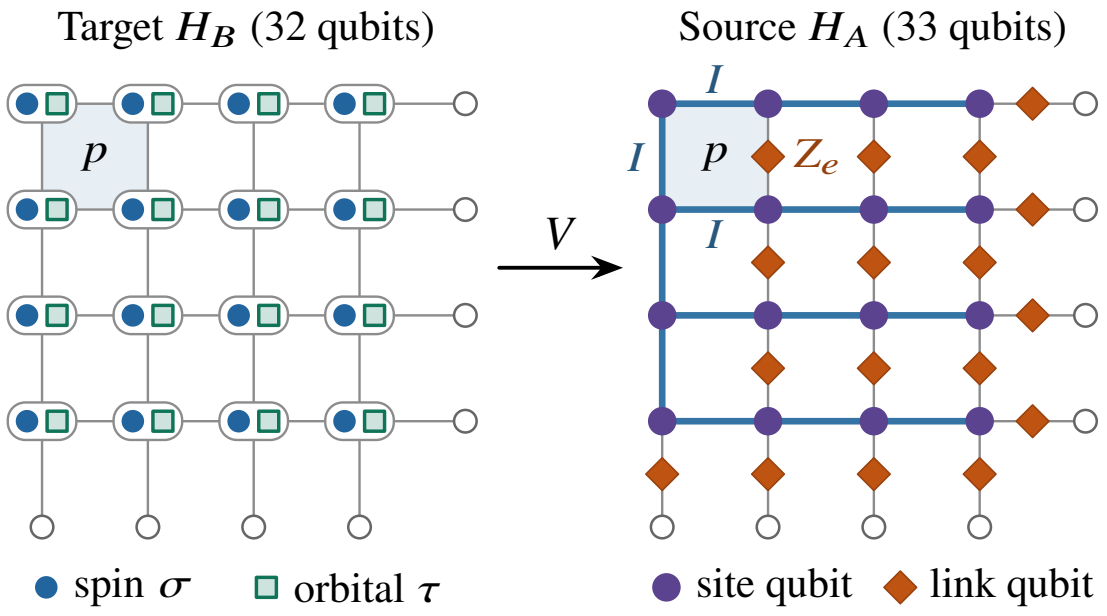
Order the even sites first, so $i<j$ for $e=(i,j)$, and
let $S_{ij}=\prod_{i<\ell<j}Z_\ell$. The Jordan--Wigner
form of the source is
\begin{equation}\label{eq:kitaev-source}
 H_A=\textstyle\sum_{e,r}A_{e,r}
 =\sum_e\bigl(\underbrace{K_eu_eY_iS_{ij}X_j}_{A_{e,1}}
 \underbrace{{}-K_eu_eX_iS_{ij}Y_j}_{A_{e,2}}\bigr).
\end{equation}
Write $H_B=\sum_{e,r}B_{e,r}$. For $r=1,2$, set
\begin{equation}\label{eq:kitaev-target}
 \pi\colon A_{e,r}\longmapsto B_{e,r}
 =-K_e\sigma_i^{p_r}\sigma_j^{p_r}
 \tau_i^{\gamma(e)}\tau_j^{\gamma(e)},
\end{equation}
where $(p_1,p_2)=(x,y)$ for $\gamma(e)\in\{1,2,3\}$.
For $\gamma(e)=4$ we interchange $x$ and $y$.

With $-K_e$ factored out, the two Pauli lists can be verified to satisfy
all three conditions for a $*$-homomorphism. Their
commutation patterns coincide, $K_A\subseteq K_B$, and
$\zeta_A(c)=\zeta_B(c)$ for every $c\in K_A$. By \appref{A},
the encoder satisfies $A_{e,r}V=VB_{e,r}$ and costs
$O(N^2)$ gates with unrestricted connectivity.

\emph{Fast-forwarding.---}Under the Jordan--Wigner transformation
$f_j=(\prod_{\ell<j} Z_\ell)(X_j+iY_j)/2$, each pair in
\cref{eq:kitaev-source} becomes a hopping term,
\begin{equation}\label{eq:kitaev-blocks}
 A_{e,1}+A_{e,2}=2iK_eu_e(f_i\dg f_j-f_j\dg f_i).
\end{equation}
Summing over the bonds with $K_e=K$ recovers the source
Hamiltonian in the main text.

Each link qubit enters $H_A$ only through $Z_e$, so
$[u_e,H_A]=0$.
For a link configuration $z\in\{0,1\}^{N+1}$, $\bra{z}u_e\ket{z}$
is $1$ on $T$ and $(-1)^{z_e}$ off $T$. By \cref{eq:kitaev-blocks},
\begin{equation}\label{eq:kitaev-link-blocks}
 \textstyle H_A=\sum_z\ket{z}\bra{z}\otimes H_A(z),\quad
 H_A(z)=\sum_{i,j} M_{ij}(z)f_i\dg f_j.
\end{equation}
Here $M(z)$ is the $N\times N$ one-particle matrix. For each
$e=(i,j)\in E$, \mbox{$M_{ij}(z)=-M_{ji}(z)=2iK_e\bra{z}u_e\ket{z}$}.
All other entries vanish. Each quadratic free-fermion block $H_A(z)$
can be fast-forwarded exponentially~\cite{AtiaAharonov2017,GuSommaSahinoglu2021}.

From $z$ and $t$, a reversible circuit computes the angles
$\boldsymbol{\theta}_z$ of $e^{-itM(z)}$ for a fixed sequence of
$O(N^2)$ two-mode rotations. We use the angles as controls
and uncompute them, giving
\begin{equation}\label{eq:kitaev-all-links}
\begin{aligned}
 \textstyle\sum_z\alpha_z\ket{z}\ket{0}\ket{\psi_z}
 &\longmapsto\textstyle\sum_z\alpha_z\ket{z}\ket{\boldsymbol{\theta}_z}\ket{\psi_z}\\
 &\longmapsto\textstyle\sum_z\alpha_z\ket{z}\ket{\boldsymbol{\theta}_z}U_z\ket{\psi_z}\\
 &\longmapsto\textstyle\sum_z\alpha_z\ket{z}\ket{0}U_z\ket{\psi_z},
\end{aligned}
\end{equation}
with $U_z=e^{-itH_A(z)}$. This gives
$e^{-itH_A}=\sum_z\ket{z}\bra{z}\otimes U_z$
without enumerating $2^{N+1}$ blocks. The largest block
error sets the operator-norm error, so $\epsilon/2$ per block
suffices for diamond-norm error $\epsilon$. For bounded $K_e$,
the gate cost for $H_A$ and, by \cref{eq:ffcost}, $H_B$ is
polynomial in $N$, input precision, $\log(2+|t|)$ and
$\log(1/\epsilon)$~\cite{AtiaAharonov2017,GuSommaSahinoglu2021}.

\emph{Ising chain.---}The target Hamiltonian on $2L-1$ spins is
\begin{equation}\label{eq:ising-target}
\begin{aligned}
   H_B={}&g\sum_{r=1}^{2L}Z_{r-1}Z_r+h\sum_{j=1}^L X_{2j-1}\\
       &+\frac{J}{L}\sum_{1\le i<j\le L}X_{2i-1}X_{2j-1},
\end{aligned}
\end{equation}
where $Z_0=Z_{2L}=I$. The last two sums are invariant under any
permutation of the odd spins. In the first sum, such a permutation
generally changes which spins are coupled.

Set $x_0=x_{2L}=0$ and define $V\ket{x}=\ket{y}$, where
$y_r=x_{r-1}\oplus x_r$ records whether there is a domain wall on
bond $r$. Since $\bigoplus_{r=1}^{2L}y_r=0$ and
$x_r=\bigoplus_{s=1}^r y_s$, the image of $V$ is exactly the
even-parity code stabilized by $\prod_r\bar Z_r$. Bars denote Pauli
operators on the bonds.

The bonds to the left and right of spin $2j-1$ form the ordered pair
$P_j=(y_{2j-1},y_{2j})$. Each bond touches exactly one odd spin, so
these $L$ pairs partition the $2L$ bond qubits. On each pair, viewed
as a four-level system, define
\begin{equation}\label{eq:pair-ops}
 F=\bar X\otimes\bar X,\qquad A=g(\bar Z\otimes I+I\otimes \bar Z)+hF .
\end{equation}
Let $A_j$ and $F_j$ denote these operators acting on $P_j$.
On $\ket{x}$, the eigenvalue of $Z_{r-1}Z_r$ is $(-1)^{y_r}$,
and flipping spin $2j-1$ flips exactly the two bits of $P_j$. Hence
\begin{equation}\label{eq:bond-map}
   \bar Z_r V=V Z_{r-1}Z_r,\qquad F_j V=V X_{2j-1}.
\end{equation}
It follows that $H_AV=VH_B$ for
\begin{equation}\label{eq:ising-source}
   H_A=\sum_{j=1}^L A_j+\frac{J}{L}\sum_{1\le i<j\le L}F_iF_j .
\end{equation}
A permutation $\sigma$ of the $L$ pairs moves both qubits of $P_j$
to $P_{\sigma(j)}$ in the same order. It sends $A_j$ to
$A_{\sigma(j)}$ and $F_j$ to $F_{\sigma(j)}$, leaving both sums
invariant.

In the Schur basis, $H_A=\bigoplus_\lambda(H_\lambda\otimes
I_{m_\lambda})$. Since each pair has dimension four, both the number
of blocks and the dimension of each $H_\lambda$ are polynomial in $L$.
We apply the Schur transform, implement $e^{-iH_\lambda t}$ controlled
on $\lambda$, and undo the transform. The multiplicity registers are
untouched. At fixed accuracy this takes polynomially many gates even
for exponentially long times~\cite{GuSommaSahinoglu2021}.

\setcounter{equation}{0}\renewcommand{\theequation}{D\arabic{equation}}\renewcommand{\theHequation}{appD.\arabic{equation}}
\phantomsection\label{app:D}\emph{Appendix D: Projector and polynomial states.---}By \cref{eq:encoder},
\begin{equation}\label{eq:stabV}
   S_cV=\overline{\zeta_B(c)}\,VW_B(c)=V\qquad\text{for } c\in K_B .
\end{equation} The word $W_B(c)$ is a multiple of the identity and therefore commutes
with all $b_j$, so $W_A(c)$ commutes with all $a_j$, because the commutation
patterns agree. The signs in
$W(c)W(c')=\pm W(c+c')$ depend only on the commutation pattern, which gives
$S_cS_{c'}=S_{c+c'}$. Finally $S_c=I$ exactly if $c\in K_A$. The $S_c$ thus
form a stabilizer group with $2^k$ elements, labeled by $K_B/K_A$. The
relative distance is the least weight of a non-identity stabilizer, counted in terms. The
projector $2^{-k}\sum_{[c]}S_c$ onto its code space has the rank
$2^{n_A-k}=2^{n_B}$, and its range contains the range of $V$, which has the
same dimension. This proves the expansion of $\Pi$ in \cref{eq:projector}.

The first equality of \cref{eq:proj} is the Choi state of the two sides of
$\Pi q_A=Vq_BV\dg$, which holds for every guide by Result~\ref{res:stat}. For the second, note that the vectors $V\ket{x}$ form an
orthonormal basis of the code space, so that
$(V\otimes\overline{V})\ket{\Phi_B}=2^{k/2}(\Pi\otimes I)\ket{\Phi_A}$, and
hence
\begin{equation}\label{eq:encchoi}
   \dket{Vq_BV\dg}=2^{-k/2}\,(V\otimes\overline{V})\dket{q_B} ,
\end{equation}
where $V=C(\,\cdot\otimes\ket{0}^{\otimes k})$: this is
the polynomial state of the target, encoded on the system and on the
reference, with the squared norm $2^{-k}N_B$. The projection of
$\ket{\psi^q_A}$ therefore has the probability $P_0=N_B/(2^kN_A)$. Since
$V\dg V=I$, applying $V\dg\otimes V\T$ to the projected state
returns $\ket{\psi^q_B}$. The reference needs no measurement of its own,
because $(S_c\otimes I)\dket{q_A}=(I\otimes S_c\T)\dket{q_A}$.
With $V_s$ and $\Pi_s$ of \appref{A} in the place of $V$ and $\Pi$, the same
computation gives the other outcomes: the projection onto the sector $s$ is
the encoded polynomial state of the sibling $s$, that of the guide evaluated
on the terms $(-1)^{s\cdot f_j}b_j$.

\setcounter{equation}{0}\renewcommand{\theequation}{E\arabic{equation}}\renewcommand{\theHequation}{appE.\arabic{equation}}
\phantomsection\label{app:E}\emph{Appendix E: Relative distance and threshold.---}Words are trace
orthogonal: $\Tr[W_A(c)\dg W_A(c')]=0$ unless $c+c'\in K_A$. By
\cref{eq:projector}, $\Pi=2^{-k}(I+\sum_{[c]\neq0}S_c)$, and $S_c$ is
proportional to $W_A(c')$ for every $c'\in c+K_A$. For $[c]\neq0$ these
$c'$ are the elements of $K_B\setminus K_A$, the new relations, so that the
least weight of such a stabilizer, counted in terms, is that of a new
relation: the last two forms of \cref{eq:gram} agree. Let
$x\in\cA_A$ be a combination of words of weight at most $t$. Then
$\Tr(S_cx)$ involves only the words $W_A(c')$ with $c'\in c+K_A$. Hence
$\Tr(S_cx)=0$ for $[c]\neq0$ if $t<\drel$, and
$\Tr(\Pi x)=2^{-k}\,\Tr(x)$: the projector differs from $2^{-k}I$ only by
words of weight at least $\drel$, which an operator of lower degree cannot
detect. With $yx\dg$ in the place of $x$, for $x$ and $y$ of the degrees
$D_x$ and $D_y$ and $t=D_x+D_y$, this gives
\begin{equation}\label{eq:trace}
   \Tr(x\dg\Pi y)=2^{-k}\,\Tr(x\dg y)\qquad\text{if } D_x+D_y<\drel ,
\end{equation}
in particular for $x$ and $y$ of degree at most $D$ with
$2D<\drel$. With $x=q_Aq_A\dg$ it gives $P_0=2^{-k}$. 

Conversely, let
$c'$ be a new relation of weight $\drel$, and split it as $c'=c_1+c_2$
with disjoint supports. The words $x=W_A(c_1)\dg$ and
$y=W_A(c_2)$ are orthogonal, $\Tr(x\dg y)=0$, because $W_A(c_1)W_A(c_2)$ is
proportional to $S_{c'}$ and not to the identity. But
$\Tr(x\dg\Pi y)=\Tr[\Pi\,W_A(c_2)W_A(c_1)]$ has the modulus
$\Tr\Pi=2^{n_B}$, because $\Pi S_{c'}=\Pi$. The two traces thus differ at
$D_x+D_y=\drel$. For $z=yx\dg$, which has the degree $\drel$, this proves
\cref{eq:gram}. If $\drel\le2D$, the split
can be chosen with $|c_1|,|c_2|\le D$. In
terms of the target, $W_B(c_1)W_B(c_2)=\alpha I$ with a phase $\alpha$: the
errors $W_A(c_1)$ and $\alpha\,W_A(c_2)\dg$ are different and have the same
syndrome, and the guide $q=W(c_1)-\alpha\,W(c_2)\dg$ has a degree of at most
$D$ and $q_B=0$, but $q_A\neq0$.

For \cref{eq:vec}, note that
$(I\otimes V\T)\ket{\Phi_A}=2^{-k/2}(V\otimes I)\ket{\Phi_B}$. Therefore
$(V\dg\otimes V\T)\dket{x}=2^{-k/2}\dket{V\dg xV}$, and $V\dg xV=\pi(x)$ for
$x\in\cA_A$. The product of two images contains the projector,
$\pi(x)\dg\pi(y)=V\dg x\dg\,VV\dg\,yV$, so that
\begin{equation}\label{eq:ipi}
   \langle\!\langle\pi(x)|\pi(y)\rangle\!\rangle=\dbra{x}\,T\dg T\,\dket{y}
   =2^{k-n_A}\,\Tr(x\dg\Pi y) ,
\end{equation}
which is the first relation of \cref{eq:projector}, whereas
$\langle\!\langle x|y\rangle\!\rangle=2^{-n_A}\,\Tr(x\dg y)$.
By \cref{eq:gram}, $\pi$ therefore preserves the
inner products of polynomials of degree at most $D$, and $T$ is an
isometry on their Choi states, exactly if $2D<\drel$, which is the condition
of HPT~\cite{ShangFranca2026}.
By \appref{A},
\begin{equation}\label{eq:conjword}
   C\dg\,W_A(c)\,C=W_B(c)\otimes Z^{f(u)},\qquad u=\Lambda_Ac .
\end{equation}
Conjugation by
$C\dg$ thus turns an error into its syndrome and $k$ flag bits $f(u)$, which
together determine the error. The projection forgets the flag bits,
whereas a unitary circuit has to erase them. If $2D<\drel$, the flag bits of
the errors of weight at most $D$ are a function of their syndromes,
$f(u)=\delta(\varphi(u))$, and evaluating $\delta$ is the relative decoding.

\setcounter{equation}{0}\renewcommand{\theequation}{F\arabic{equation}}\renewcommand{\theHequation}{appF.\arabic{equation}}
\phantomsection\label{app:F}\emph{Appendix F: Classical Hamiltonians and DQI.---}For classical Hamiltonians the three maps
are those of a classical code and of its dual~\cite{MacWilliamsSloane}. Let
$b_j=Z^{g_j}$, where $g_j\in\FF^n$ is the $j$th row of a matrix
$G\in\FF^{m\times n}$ of rank $n$, and let the source consist of $m$ free
spins, $a_j=Z_j$. Then $H_B$ is a classical cost function, a max-XORSAT
instance if $h_j=\pm1$, and $H_A$ is a paramagnet without relations, so
$k=m-n$. Since $Z_j\ket{Gx}=(-1)^{g_j\cdot x}\ket{Gx}$, the encoder is
\begin{equation}\label{eq:gen}
   V\ket{x}=\ket{Gx},\qquad x\in\FF^n .
\end{equation}
It maps the message $x$ to a codeword of the code $\cC=\{Gx\}$ with the
generator matrix $G$. The words $Z^c$ are labeled by the Hadamard basis,
$\ket{\tilde c}=\Had^{\otimes m}\ket{c}=Z^c\ket{+}^{\otimes m}$. In this
basis the adjoint acts as
\begin{equation}\label{eq:check}
   V\dg\ket{\tilde c}=2^{-k/2}\,\ket{\widetilde{G\T c}} ,
\end{equation}
because $c\cdot Gx=G\T c\cdot x$. It maps the error $c$ to its syndrome for
the dual code $\cC^\perp=\ker G\T$, whose parity-check matrix is $G\T$. The
same two registers are thus the physical and the logical space in the
computational basis, and the error and the syndrome register of
DQI~\cite{JordanDQI2025} in the Hadamard basis. In
\cref{eq:labels}, $\Gamma$ and $\Gamma^\star$ contain $G$ and $G\T$ as
blocks,
\begin{equation}\label{eq:blocks}
   \Gamma=\begin{pmatrix}G&0\\0&L\end{pmatrix},\qquad
   \Gamma^\star=\begin{pmatrix}L\T&0\\0&G\T\end{pmatrix},
\end{equation}
with any matrix $L$ that satisfies $G\T L=I$: logical bit flips are mapped
by $G$, and physical phase flips are mapped by $G\T$. By \cref{eq:kernels} the dual code is the code of
relations, $\cC^\perp=K_B$, and $\drel$ is the dual distance of $\cC$.

\end{document}